\documentclass[lettersize,journal]{IEEEtran}
\usepackage{amsmath,amsfonts}
\usepackage{algorithmic}
\usepackage{algorithm}
\usepackage{array}
\usepackage[caption=false,font=normalsize,labelfont=sf,textfont=sf]{subfig}
\usepackage{textcomp}
\usepackage{stfloats}
\usepackage{url}
\usepackage{verbatim}
\usepackage{graphicx}
\usepackage[noadjust]{cite}
\usepackage{bm}
\usepackage{threeparttable,multirow}
\usepackage{xcolor}
\usepackage{eso-pic}
\begin{document}
\bstctlcite{IEEEexample:BSTcontrol}

\title{Pushing the Capacity–Throughput Frontier of High-bandwidth Flash via Sparse Attention in LLM}

\author{Yongjoo Jang, 
\IEEEmembership{Student Member, IEEE}, 
Duhyeon Kim, 
and Jaeha Kung, \IEEEmembership{Senior Member, IEEE}
\thanks{This work was supported in part by the IITP under Grant RS-2023-00229849 and by the “Advanced GPU Utilization Support Program” funded by the Government of the Republic of Korea (Ministry of Science and ICT).}
\thanks{Yongjoo Jang, Duhyeon Kim, and Jaeha Kung are with the School of Electrical Engineering, Korea University, Seoul 02841, South Korea (e-mail: jyjoo@korea.ac.kr; kdhluck@korea.ac.kr; jhkung@korea.ac.kr).}
\thanks{(Corresponding author: Jaeha Kung.)}
}

\maketitle
\AddToShipoutPictureFG*{%
  \AtPageUpperLeft{%
    \put(0,\LenToUnit{-20pt}){%
      \makebox[\paperwidth][c]{%
        \scriptsize
        \begin{tabular}[t]{@{}c@{}}
          This article has been accepted for publication in IEEE Computer Architecture Letters. This is the author's version which has not been fully edited and content may change prior to final publication. \\
          Citation information: DOI 10.1109/LCA.2026.3765598.
        \end{tabular}%
      }%
    }%
  }%
}
\AddToShipoutPictureFG*{%
  \AtPageLowerLeft{%
    \put(0,\LenToUnit{15pt}){%
      \makebox[\paperwidth][c]{%
        \scriptsize
        \begin{tabular}[b]{@{}c@{}}
          \copyright~2026 IEEE. Personal use of this material is permitted. Permission from IEEE must be obtained for all other uses, in any current or future media, including reprinting/republishing this material for\\
          advertising or promotional purposes, creating new collective works, for resale or redistribution to servers or lists, or reuse of any copyrighted component of this work in other works.
        \end{tabular}%
      }%
    }%
  }%
}

\begin{abstract}
High-bandwidth flash (HBF) is a promising solution for large language model (LLM) inference serving because of its large capacity.
However, its limited bandwidth relative to capacity constrains throughput gains.
Sparse attention reduces key–value (KV) cache reads, but how plane-load imbalance affects its throughput benefits in batched serving remains unclear.
In this work, we quantify these benefits for decode nodes by incorporating plane-load statistics from real requests into LLM inference.
We also present a cluster-based sparse attention configuration tailored to HBF-based LLM serving architecture.
Under a 100-ms TPOT SLO with 16 GPUs, our proposal improves long-context throughput by 3.33× for Llama 3.1 405B and 2.61× for Llama 4 Maverick on average across both 1- and 4-$\mu$s HBF page-read latency.
\end{abstract}


\section{Introduction} 

\IEEEPARstart{S}{erving} LLM inference requires unprecedented memory capacity compared to recent years~\cite{wu2026combating}.
To achieve both high-quality and high-throughput LLM inference, the model size becomes larger and the number of concurrently processed queries (= batch size) gets higher.
In addition, the context length of LLM becomes longer with the advent of agentic AI~\cite{wu2026combating}.
There has been a plethora of research to alleviate this capacity-wall problem from software-level techniques, e.g., model or key-value (KV) cache compression, to hardware innovations, e.g., high-bandwidth flash (HBF).
\par

\begin{figure}[!t]
\centering
\includegraphics[width=\columnwidth]{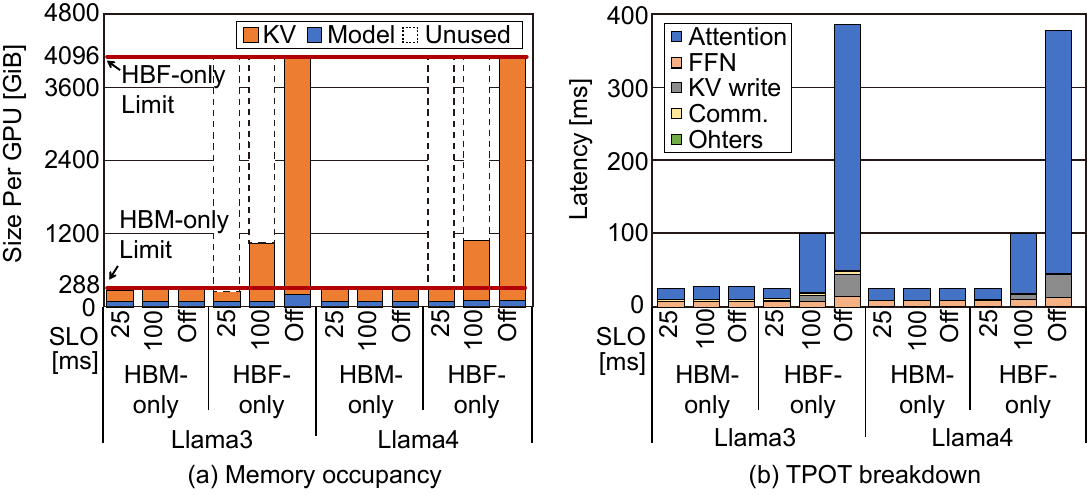}
\caption{Memory occupancy and TPOT breakdown comparisons (8 GPUs).}
\label{fig:motiv}
\end{figure}

The HBF is a promising architectural solution to the growing demand for memory capacity, providing nearly $10\times$ that of HBM with comparable data bandwidth~\cite{ocp2026hbf}.
However, the large capacity does not necessarily lead to an increase in system throughput because its bandwidth does not scale proportional to its capacity.
Consequently, as shown in Fig.~\ref{fig:motiv}\,(a), satisfying $25 \,\,\text{and}\,100\,\mathrm{ms}$ time per output token (TPOT) target leaves most of HBF-only system's capacity unused.
To alleviate this bandwidth-induced capacity under-utilization, sparse attention methods are recently utilized~\cite{hynix2026sparsetier,jonna2026splash} to improve HBF-based system performance by reducing KV cache reads.

However, these methods do not  characterize how token-level sparsity on real requests translates into plane-load imbalance across serving batch sizes (Fig.~\ref{fig:imb}).
One~\cite{hynix2026sparsetier} uses a trained indexer~\cite{lai2026minimax} that selects the highest-scoring KV block (e.g., $256\,\text{KiB}$), making it difficult to isolate the benefits of sparse attention because removing the module sacrifices accuracy.
This method also lacks an analysis of token-level statistics.
The other~\cite{jonna2026splash} addresses plane-load imbalance through hardware/software co-design, but does not consider the performance improvement from the reduction in imbalance as batch size increases.

In this paper, we address these limitations by characterizing cluster-based sparse attention on HBF-based decode nodes.
Our analysis uses RetroInfer~\cite{chen2026retroinfer} to evaluate the benefits of sparse attention without relying on a specially trained module.
In addition, to reduce the HBM memory usage, we modify its configuration suited to HBF while preserving accuracy.
KV cache access statistics are obtained by running real requests through Llama-3.1-405B and Llama-4-Maverick.
We use these statistics to characterize plane-level access imbalance across batch sizes and evaluate the throughput gains from sparse attention under different TPOT service-level objectives (SLOs).

\section{Background and Motivation}
\label{sec:bg}

\textit{High-Bandwidth Flash}: HBF stack consists of a single base die and 8$\sim$16 NAND dies, vertically stacked with TSV interconnects through these dies.
Each NAND die has multiple low-latency NAND planes that can be read in parallel, thereby providing high read bandwidth comparable to HBM~(e.g., $1.6\,\text{TB/s}$).
To achieve maximum bandwidth for read and write operations, planes operate in an interleaved manner, unless consecutive commands access the same plane.
By stacking high-density NAND dies, HBF provides an order-of-magnitude larger capacity than HBM~(e.g., $512\,\text{GB}$ per stack), making it attractive for LLM deployment.

\textit{LLM Inference/Serving}: 
LLM consists of multiple decoder blocks, each containing an attention module and a feed-forward network~\cite{son2026exploring}.
Running LLM inference is divided into two stages: a compute-intensive \textit{prefill} stage and a memory-intensive \textit{decode} stage.
The prefill stage processes all input tokens of a request in parallel with matrix-matrix multiplications, whereas the decode stage generates one token per request auto-regressively with repeated access to entire KV cache.
Modern serving systems handle this discrepancy by physically disaggregating two stages into \textit{prefill}-nodes and \textit{decode}-nodes.

However, for long-context inference, the growing KV cache read at every step makes attention the dominant component of TPOT on decode nodes (Fig.~\ref{fig:motiv}\,(b)).
For LLM serving, a key objective is to maximize throughput while satisfying SLO.
Using HBF provides the capacity to serve more concurrent requests, which results in a linear increase in the KV cache read latency.
There are two reasons: (\textit{i})~HBF bandwidth does not scale proportionally with its capacity~\cite{ocp2026hbf}, and (\textit{ii})~each decoding step reads the whole KV cache per individual request for the dense attention.

\textit{Sparse Attention on HBF}: 
Several studies apply sparse attention to HBF deployment to decrease KV cache read.
SparseTier~\cite{hynix2026sparsetier} evaluates MiniMax-M3, which relies on a trained indexer~\cite{lai2026minimax} to select 256-KiB KV blocks. 
While these blocks can be efficiently read across HBF dies in an interleaved manner, SparseTier does not examine die- and plane-level conflicts at token granularity.
SPLASH~\cite{jonna2026splash} mitigates plane-load imbalance through page striping and selection limits per plane, leaving its imbalance dynamics at larger batch sizes unexplored. 
Overall, neither method characterizes how token-level KV cache access of sparse attention on real requests affect plane-load imbalance and serving performance.

\textit {Our goal}: 
Our goal is to evaluate how token-level KV cache accesses of sparse attention on real requests affect plane-load imbalance and throughput on HBF.
Specifically, we trace $4\,\text{KiB}$ HBF page accesses and analyze throughput across models, workloads, GPU counts, and TPOT SLOs.

\section{Sparse Attention on HBF}
\label{sec:sahbf}

\begin{table}[!t]
  \caption{Sparse Attention Configurations and Their Accuracy}
  \label{tab:config}
  \centering
  \footnotesize
  \setlength{\tabcolsep}{4pt}
  \begin{threeparttable}
    \begin{tabular}{@{}lcccccc@{}}
      \hline
      & \multirow{2}{*}{$S_p$/$S_d$/$W_l$} & Ret./Est. &
      \multicolumn{2}{c}{RULER-128K} & \multicolumn{2}{c}{AIME24} \\
      & & (\%) & Llama & Qwen & Llama & Qwen \\
      \hline
      Full attention & --- & --- & 75.6 & 71.7 & 80.0 & 90.0 \\
      RetroInfer~\cite{chen2026retroinfer} & 8K/1,024/64 & 1.8/23.2 & 74.7 & 71.5 & 80.0 & 83.3 \\
      Ours (proposed) & 8K/64/256 & 1.8/98.2 & 75.1 & 71.3 & 83.3 & 80.0 \\
      \hline
    \end{tabular}
    \begin{tablenotes}[flushleft]
      \scriptsize
      \item 
      $S_p$/$S_d$: prefill/decode segment sizes for clustering;
      $W_l$: sliding-window size;
      Ret./Est.: retrieval/estimation ratio; RULER-128K: mean of 13 tasks; AIME24: pass@8.
    \end{tablenotes}
  \end{threeparttable}
\end{table}

\begin{figure}[!t]
    \centering
    \includegraphics[width=\columnwidth]{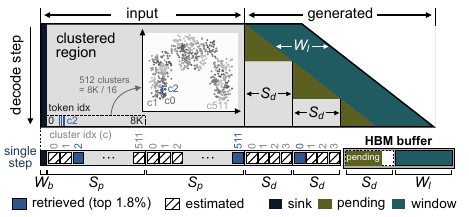}
    \caption{Cluster-based sparse attention over decode steps (top) and at one step (bottom) with $S_p=8\text{K}$ and $S_d=64$. Dots are 2D-projected keys via PCA.}
    \label{fig:sparse_config}
\end{figure}

{\color{black}Sparse attention methods can be categorized into \textit{fixed-pattern}, \textit{block-based}, and \textit{cluster-based} approaches~\cite{sun2025efficient}.
Fixed-pattern methods attend to predetermined positions (e.g., sliding windows), while block-based methods select fixed-size chunks of consecutive KV tokens~\cite{tang2024quest}.
However, both approaches have been shown to achieve lower accuracy than the cluster-based one~\cite{chen2026retroinfer}, which groups similar keys into clusters and fetches only the most query-relevant ones.
Thus, we adopt RetroInfer~\cite{chen2026retroinfer}, a training-free cluster-based method that preserves near-full-attention accuracy even on long-reasoning tasks.
}

{\color{black} The KV cache in cluster-based sparse attention is divided into three parts at each decode step~\cite{chen2026retroinfer}: always-attended, retrieved, and estimated.
As illustrated in Fig.~\ref{fig:sparse_config}, the always-attended part consists of the first $W_b$ sink tokens (never clustered), the latest $W_l$ window tokens, and $0$ to $S_d-1$ pending tokens that have left the window and await clustering.
The remaining tokens are grouped into segments of $S_p$ (prefill) and $S_d$ (decode) tokens, and clustered (e.g., via $k$-means) within each segment, producing per-cluster metadata (centroid, size, and value-sum).
The retrieved part comprises the top-$R$ clusters ($R$ set by a \textit{retrieval ratio}) maximizing the query--centroid dot product, while the estimated part is chosen from the remaining clusters by a predetermined \textit{estimation ratio} and approximated using metadata without KV reads.
Both ratios are the fractions of retrieved and estimated clusters among all KV clusters; unselected ones are excluded from attention.
}

Since the window and pending tokens remain unclustered during each decoding step, writing them to HBF would require reading them back to GPU for clustering and rewriting to HBF.
In other words, they need to be buffered outside HBF until clustered to avoid the write overhead.
 After clustering, the previously unclustered KV cache buffered in HBM are written, together with the newly generated cluster metadata, to HBF planes in an interleaved manner.
This temporary buffer should be reserved up to `$W_l+S_d$' KV tokens per request, corresponding to 535.5\,MiB for Llama 3.1 405B in RetroInfer configuration.
Therefore, we use HBM as a buffer because the SRAM capacity in HBF (40\,MiB per stack) limits the acceptable batch size.
{\color{black} We also reduce $S_d$ from 1,024 to 64 and increase $W_l$ from 64 to 256 to minimize the HBM buffer reservation per request from 1,088 to 320 tokens (161.4 MiB), while preserving accuracy comparable to RetroInfer (Table~\ref{tab:config})}.

\textit{Estimation Ratio}: 
4\,KiB-aligned reads of HBF make it possible to raise the estimation ratio to include all non-retrieved clusters with only marginal read overhead.
{\color{black}The size of each cluster's value-sum is~$256$\,B, so a $4$\,KiB page can hold 16 per-cluster value-sums.}
Even if only a few of those 16 value-sums are read from a single page, the full page must be read.
Specifically, the number of pages required to read cluster metadata for a 23.2\% estimation ratio amounts to 55--91\% of that required for a 98.2\%.
In addition, the increased estimation ratio can improve accuracy~\cite{chen2026retroinfer} while its read overhead accounts for only a small fraction of TPOT as shown in Fig.~\ref{fig:breakdown}.
Thus, we propose to increase the estimation ratio from 23.2\% to 98.2\% for the HBF-oriented architecture.

\begin{figure}[!t]
\centering
\includegraphics[width=\columnwidth]{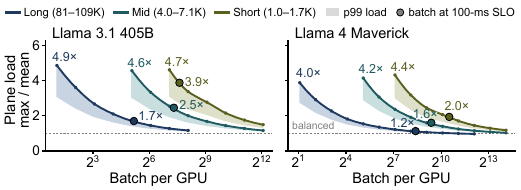}
\caption{Plane-load imbalance (max/mean within the GPU with the busiest plane, averaged over layers and steps) vs. batch size per GPU.  Evaluated on 8 GPUs with parallelism fixed to the configuration at 100-ms SLO. Each curve begins at the batch size where the mean plane load reaches one page. Values in parentheses indicate the interquartile ranges (IQR) of context lengths.}
\label{fig:imb}
\end{figure}

\textit{Plane-load Imbalance Characterization:}
To maximize read parallelism, KV pages are written in an interleaved manner across HBF planes~\cite{ocp2026hbf}.
Dense attention reads all of these pages at each decoding step, whereas sparse attention reads only a query-dependent subset, causing \textit{plane-load imbalance}~\cite{jonna2026splash}.
Our analysis in Fig.~\ref{fig:imb} shows that the maximum-to-mean plane-load ratio decreases with batch size, falling to 1.2--1.7$\times$ for Long context under 100-ms SLO.
Here, the mean represents the ideal per-plane read load if the selected KV pages were stored consecutively and evenly interleaved across planes.
Considering the realistic plane-load imbalance at various batch sizes, we evaluate its impact on actual throughput.

{\color{black} For the same workload, batch size, and parallelism configuration}, TPOT saving over dense attention, $\Delta T$, can be formulated as
\begin{equation}
\Delta T \approx T_{\mathrm{KV,Dense}}(1-\gamma I)-T_{\mathrm{alg}},
\label{eq:sparse_benefit}
\end{equation}
where $T_{\mathrm{KV,Dense}}$ is the KV-read latency for dense attention, $\gamma$ is the sparse-to-dense mean per-plane KV-page read ratio, $I$ is the plane-load imbalance, and $T_{\mathrm{alg}}$ is added sparse-attention algorithm latency, including top-$R$ selection and metadata accesses.
The same formulation can be applied to other sparse-attention algorithms using their respective $\gamma$, $I$, and $T_{\mathrm{alg}}$.

\begin{table}[!t]
  \caption{Memory Configurations Used for Decoding}
  \label{tab:memory_config}
  \centering
  \setlength{\tabcolsep}{4pt}
  \begin{threeparttable}
    \begin{tabular*}{\columnwidth}{@{\extracolsep{\fill}}lccccc@{}}
      \hline
      \multicolumn{1}{c}{\multirow{2}{*}{Configuration}} &
      \multirow{2}{*}{Stacks} &
      Capacity & Read BW & Write BW & HBF latency \\
      & & (GiB) & (TB/s) & (TB/s) & ($\mu\mathrm{s}$) \\
      \hline
      HBM-only & $8 / 0$ & $288 / \text{---}$ &
      $12.8 / \text{---}$ & $12.8 / \text{---}$ & --- \\
      HBF-only & $0 / 8$ & $\text{---} / 4096$ &
      $\text{---} / 12.8$ & $\text{---} / 0.128$ & $1 / 100$ \\
      HBF-L & $1 / 7$ & $36 / 3584$ &
      $1.6 / 11.2$ & $1.6 / 0.112$ & $1 / 100$ \\
      HBF-H & $1 / 7$ & $36 / 3584$ &
      $1.6 / 2.8$ & $1.6 / 0.112$ & $4 / 100$ \\
      \hline
    \end{tabular*}
    \begin{tablenotes}[flushleft]
      \scriptsize
      \item Stacks, capacity, and BW: HBM/HBF order;
      HBF latency: read/program order.
    \end{tablenotes}
  \end{threeparttable}
\end{table}

\section{Methodology}
\label{sec:methodology}

\begin{figure}[!t]
\centering
\includegraphics[width=\columnwidth]{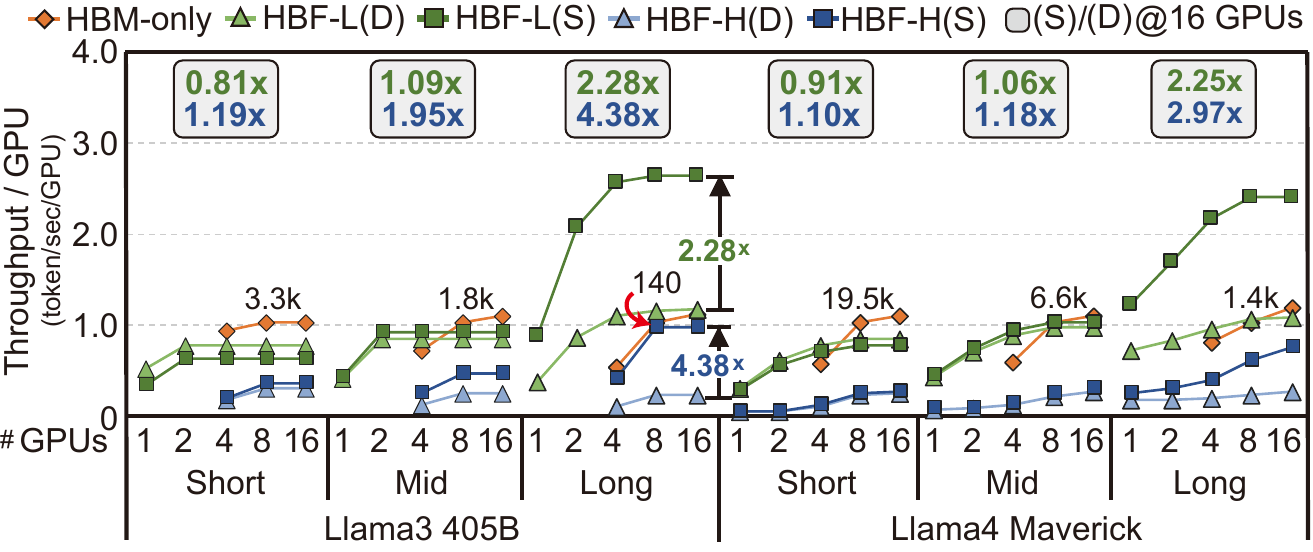}
\caption{Per-GPU throughput normalized to HBM-only 8 GPUs (100-ms SLO).}
\label{fig:tps}
\end{figure}

\textit{Hardware Configuration}:
Table~\ref{tab:memory_config} summarizes the GPU-memory configurations.
HBM-only places eight HBM stacks per GPU, each providing 36\,GiB and 1.6\,TB/s of read and write bandwidth.
HBF-L and HBF-H replace seven of them with HBF stacks, keeping one HBM stack for the pending buffer of sparse attention (Sec.~\ref{sec:sahbf}) and intermediate data.
Each HBF stack provides 512\,GiB with 16 NAND dies of 25 planes each (2,800 planes per GPU)~\cite{sandisk2025hbf,ocp2026hbf,son2026exploring}.
HBF-L (low latency) reads a $4$\,KiB page in $1\,\mu$s and thus reaches $1.6$\,TB/s per stack~\cite{son2026exploring}, whereas HBF-H (high latency) assumes the $4$-$\mu$s page read of NAND flash~\cite{jonna2026splash}.
All HBF stacks program a page in $100\,\mu$s~\cite{son2026exploring,kyung2026hbfkv}, giving 16\,GB/s of write bandwidth per stack. 
GPUs communicate over NVLink (1.8\,TB/s) within a node of up to eight GPUs and over InfiniBand (100\,GB/s) across nodes~\cite{son2026exploring}.

\textit{Simulation Methodology}:
We extend LLMSimulator~\cite{llmsimulator} with operation-level modeling of RetroInfer-based sparse attention.
For each configuration, we select the combination of data, tensor, pipeline, and expert parallelism that maximizes throughput under the TPOT SLO.
Prefill--decode disaggregation and continuous batching are assumed, with steady-state arrivals keeping batches full.
The evaluation focuses on decode nodes because compute-bound prefill benefits little from HBF~\cite{son2026exploring}.
Storage-specific control logic, such as garbage collection and wear leveling, is not considered.
This simplification is motivated by the low write amplification factor (WAF) of 1.02 assumed for sequential KV-cache writes~\cite{kyung2026hbfkv}.
We will publicly release the code.

\textit{Models and Workloads}:
For fair comparison with prior HBF-based serving systems, we use the same models and workloads as Son et al.~\cite{son2026exploring}: Llama 3.1 405B (dense) and Llama 4 Maverick (MoE) with Short, Mid, and Long workloads.
For Maverick, we apply sparse attention only to its 12 global attention layers, while retaining 8K-token chunked attention in the remaining 36 layers.

\textit{Plane-load Modeling}:
We model the plane loads of clusters actually retrieved by real workload requests.
{\color{black} These clustered KV caches are stored in an interleaved manner across all HBF planes in each GPU by mapping page $p$ to plane $p \bmod 2{,}800$ (with metadata interleaved separately)}.
For each workload, we sample $B$ requests per batch with replacement from a pool of 254 (Short), 157 (Mid), or 48 (Long) requests within $\pm$50\% of the workload's mean input length.
Bootstrapping~\cite{efron1979bootstrap} the Long pool at $B=1{,}024$ yields 1.3\% (405B) and 1.8\% (Maverick) variation in the maximum plane load ($1\sigma$).

\section{Evaluation Results}
\label{sec:eval}

Fig.~\ref{fig:tps} compares per-GPU throughput across 1--16 GPUs under a 100-ms TPOT SLO, normalized to the eight-GPU HBM-only case for each model and workload.
(D) and (S) denote dense and sparse attention, and orange, green, and blue indicate HBM-only, HBF-L, and HBF-H, respectively.
Each boxed value is the sparse-to-dense throughput ratio (S/D ratio) of HBF-L and HBF-H at 16 GPUs.

\textbf{Observation 1: Throughput gains from sparse attention grow with context length.}
For Long, (S) achieves substantially higher throughput than the corresponding (D), with a much larger relative gain than for Short or Mid (`D' shows higher throughput than `S' in HBF-L with Short).
Because attention accounts for a larger share of decoding time at longer contexts~\cite{son2026exploring}, applying sparse attention saves a larger fraction of total decoding time, enabling greater per-GPU throughput gains.
In addition, the relatively low plane-load imbalance for Long
further amplifies these gains.

\textbf{Observation 2: Throughput gains from sparse attention increase with read latency of HBF.}
Sparse attention achieves a higher S$/$D\,ratio on HBF-H than on HBF-L at 8/16 GPUs, as fewer GPUs restrict sparse-attention gains.
HBF-H's higher read latency increases the cost of KV\,cache reads, so the same proportional reduction in KV\,cache reads can yield a larger throughput gain on HBF-H than on HBF-L.

\begin{figure}[!t]
\centering
\includegraphics[width=\columnwidth]{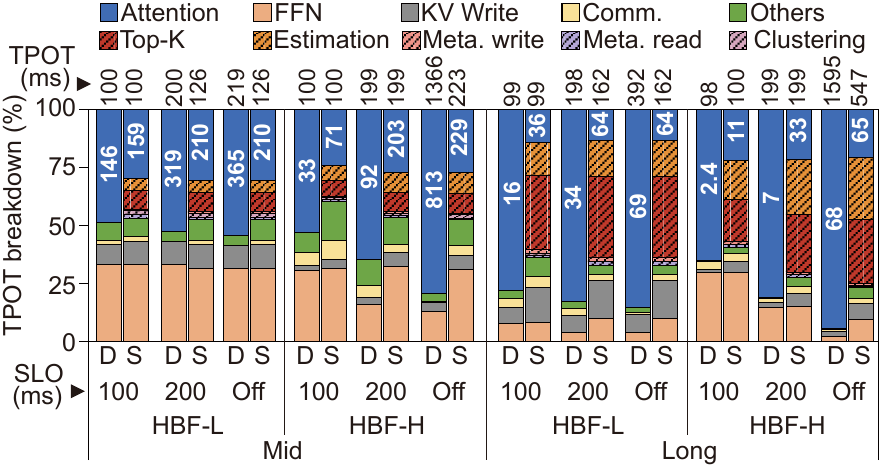}
\caption{Breakdown of TPOT (Llama3 405B w/\,8\,GPUs). The dashed regions are extra operations required for sparse attention. The value in white indicates per-GPU batch size.
`D' and `S' mean dense and sparse attention, respectively.}
\label{fig:breakdown}
\end{figure}

This difference in S$/$D\,ratio between HBF-H and HBF-L is largest for Long (gray boxes in Fig.~\ref{fig:tps}).
HBF-H reaches S$/$D\,ratios of 4.38$\times$ and 2.97$\times$ for Llama 3.1 405B and Llama 4 Maverick, respectively, compared to 2.28$\times$ and 2.25$\times$ on HBF-L.
This is because KV\,cache reads account for a larger share of TPOT for Long under dense attention than for Short or Mid (Fig.~\ref{fig:breakdown}), widening the S$/$D\,ratio gap between HBF-H and HBF-L across increasing context length.

\begin{figure}[!t]
\centering
\includegraphics[width=\columnwidth]{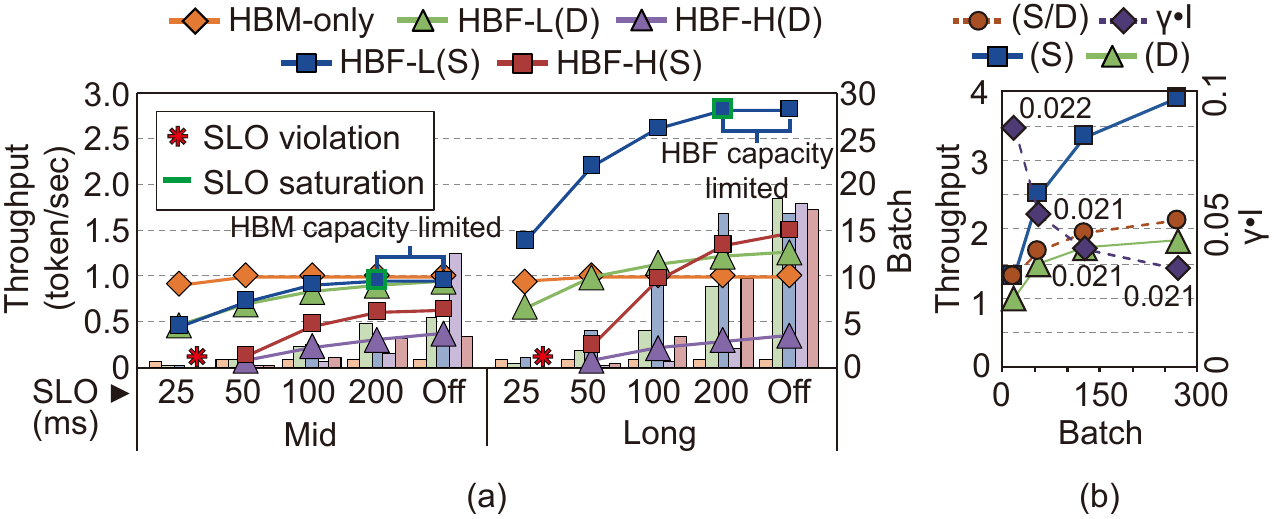}
\caption{Llama3 405B w/\,8\,GPUs (a) Effect of the TPOT SLO. Throughput and batch size are normalized to HBM-only at 100-ms SLO. (b) Effect of batch size (total across all 8 GPUs) on HBF-L for Long, with the parallelism configuration selected for the 100-ms SLO fixed. Throughput of dense (D) and sparse (S) is normalized to dense throughput at the smallest batch size. (S/D) is the Sparse-to-Dense throughput ratio at each batch. Labels beside the \(\gamma\cdot I\) points indicate the corresponding \(\gamma\) values.}
\label{fig:slo}
\end{figure}

\textbf{Observation 3: Sparse-attention throughput can saturate under relaxed SLOs.}
Fig.~\ref{fig:slo} evaluates the effect of SLO relaxation on throughput using eight GPUs.
We refer to the point beyond which further SLO relaxation no longer increases throughput as \textit{SLO saturation}.
Sparse-attention (HBF-L(S)) throughput reaches this point at 200 ms for Mid and Long.
In contrast, dense attention (HBF-L(D)) throughput for both context lengths increases slightly from 200 ms to Offline.

Fig.~\ref{fig:breakdown} shows the TPOT breakdown for dense and sparse attention on HBF-L and HBF-H with the same eight GPUs.
The batch size of HBF-L(S) for Mid and Long remains unchanged from 200~ms to Offline because memory capacity limits further batch growth (Fig.~\ref{fig:slo}\,(a)).
The breakdown also shows that additional processing (e.g., cluster retrieval and estimation) required by sparse-attention accounts for a substantial portion of TPOT, particularly for Long.
In Fig.~\ref{fig:slo}\,(b),  $\gamma$ remains nearly constant, while \(\gamma\cdot I\) decreases more slowly as batch size increases. 
Therefore, according to (\ref{eq:sparse_benefit}), the increase in $1-\gamma I$ becomes smaller at larger batches, while $T_{\mathrm{alg}}$ continues to grow.
Thus, additional memory can enable larger batches, but the resulting S/D gains are expected to diminish, making reductions in $T_{\mathrm{alg}}$ important for further gains.

\section{Conclusion and future work}

We characterized cluster-based sparse attention on HBM--HBF decode nodes by combining KV cache access statistics from real requests with serving simulation.
Sparse attention provides greater throughput gains at longer contexts and on higher-latency HBF, while larger batches mitigate plane-load imbalance.
However, memory-capacity limits can cause throughput saturation, while additional memory is expected to yield diminishing throughput gains. 
Reducing sparse-attention costs is important for further improvement. 
Moreover, maintaining low WAF is important because higher WAF may reduce sparse-attention throughput gains. 
We leave detailed modeling of storage-specific control logic to future work.

\bibliographystyle{IEEEtran}
\bibliography{refs}

\vfill

\end{document}